# Nanocavity-enabled anti-Stokes initialisation of trions in quantum dots

Lille Børresen[1], Zhenyao Jiang[1], Rowena Davies[2], Shijie Zhu[1], Ishaan Lohia[1], Caterina Ducati[2], Jeremy J. Baumberg[1*], Rakesh Arul[1*]

[1] Nanophotonics Centre, Cavendish Laboratory, University of Cambridge, Cambridge, CB3 0US, UK
[2] Department of Materials Science and Metallurgy, University of Cambridge, Cambridge CB3 0FS, UK
*email: ra554@cam.ac.uk, jjb12@cam.ac.uk

**Anti-Stokes photoluminescence (asPL) from colloidal semiconductor quantum dots (QDs), where light appears at higher photon energy than an optical pump, has application in upconversion light harvesting, optical cooling, and sub-bandgap LED pumping. This phenomenon is important for both technological applications and fundamental understanding of QD defect states and photophysics. Plasmonic nanocavities elicit unconventional optical behaviours from QDs, due to their extreme optical field confinement. Here, CdSe/CdS core/shell QDs embedded in plasmonic nanocavities display asPL for pump photons detuned up to 400 meV below the QD exciton. Such large anti-Stokes shifts are rarely observed. A narrow excitation resonance at 360 meV below the exciton, a linear power dependence, and a shorter prompt decay than Stokes PL (sPL) support a surface-state-assisted pathway to emissive trion-like configurations. Bright and dim asPL populations have comparable mean photon delays, indicating that fluctuations primarily modulate access to the emitting state. We propose a cycle in which charge priming enables sub-gap absorption and near-band-edge recombination, while non-equilibrium interfacial processes supply the energy required for repeated emission. Exciton-polariton signatures and correlated enhancement of asPL and ligand Raman scattering further reveal the influence of the local nanocavity environment. These results provide a route to probe individual sub-gap pathways and explore selective optical access to charged QD states for quantum technologies and optoelectronics.**

## Introduction

Colloidal semiconductor quantum dots (QDs) combine size-tuneable, narrowband emission with high quantum yields, enabling commercial displays[1] and emerging light sources for quantum technologies[2–4]. Despite advances in controlling their electronic and optical properties[5,6], sub-bandgap states still limit emission efficiency and stability[7–9]. Surface defects[10,11], localised electronic states[12], and ligand interactions[13–15] can trap charge, causing photoluminescence (PL) blinking, spectral diffusion, and non-radiative losses[8]. Understanding these states is therefore essential to controlling QD emission.

Plasmonic nanocavities provide access to weak optical processes through extreme electromagnetic confinement.[16] The nanoparticle-on-mirror geometry (NPoM, **Figure 1e**) confines light within a nanoscale gap between metal facets. Large Purcell factors modify emitter decay rates[17–19], and enhance otherwise weak optical signals[20]. Proximity to plasmonic surfaces can also enhance QD phonon modes[21,22] and multiphoton emission[23]. The NPoM platform has enabled single-QD strong coupling[24], single-QD electroluminescence[25] and enhanced emission[26], establishing a platform for investigating QD states and transitions.

In anti-Stokes photoluminescence (asPL) emitted photons have higher energies than the excitation, opening avenues in light harvesting, bioimaging, theranostics and optical cooling. asPL has been observed in colloidal QDs[27–29], spin-coated QDs[30], and QDs embedded in glass[31,32], but weak signals limit measurements at the single-QD level and practical applications[28,33]. The underlying mechanisms remain debated[34], with proposed routes including multiphoton absorption, energy transfer and phonon-assisted excitation. Plasmonic nanocavities enhance upconversion in transition metal dichalcogenides[35,36] and organic molecules[37,38], suggesting a route to resolve the corresponding pathways in QDs.

Trions, comprising an exciton and an additional electron or hole, connect optical emission to the charge and spin of a resident carrier. In epitaxial QDs, trion transitions enable optical spin initialisation and readout, providing a basis for spin–photon interfaces.[39,40] However, trions in bare QDs often suffer from reduced brightness, increased Auger recombination, and low direct excitation efficiency. Selective access to charged excited states could therefore benefit quantum light sources and the management of carrier injection and Auger losses in optoelectronic devices. Sub-gap excitation offers an additional advantage by spectrally separating the pump from the emitted light.

Here, we confine QDs within individual plasmonic NPoM nanocavities and observe strong upconverted asPL under continuous-wave (CW) excitation well below the band edge. A narrow excitation resonance and excitation-dependent decay support a surface-state-assisted pathway to emissive trion-like configurations. Bright and dim emission populations have comparable mean photon delays, suggesting that fluctuations primarily modulate access to the emitting state. We propose a charge-primed cycle in which interfacial processes sustain repeated sub-gap excitation and near-band-edge emission.

## Results and Discussion

### Nanocavity-enhanced anti-Stokes photoluminescence

CdSe/CdS core/shell QDs are assembled into close-packed monolayers (MLs) on Au-coated substrates using a liquid-air assembly process[41] (Methods, **Figure 1a-d**). The QDs have a diameter of 12 nm and an additional 2 nm oleic acid ligand coating. Depositing 80 nm Au nanoparticles (AuNPs) forms NPoMs, confining light within the QD-filled gap between each AuNP and the Au film (**Figure 1e**). Above-bandgap excitation produces Stokes PL (sPL) at 634 ± 2 nm (**SI Figure S1b-e**), with absorbance consistent with previous reports[42].

Dark-field (DF) scattering reveals a dominant cavity resonance at $\lambda_c \sim 650$ nm (**Figure 1g**) consistent with simulations (**SI Figure S2**) and previous measurements[24]. The dominant cavity mode extends laterally across only 1-3 QDs.[24] Particle-to-particle variations reflect differences in AuNP size and facet shape[43], while split DF spectra are consistent with strong light-matter coupling and exciton-polariton formation[24], discussed below (**SI Section S3**). Self-assembly produces many NPoMs rapidly and reproducibly, with asPL retained after at least one year of ambient storage (**SI Figure S4**).

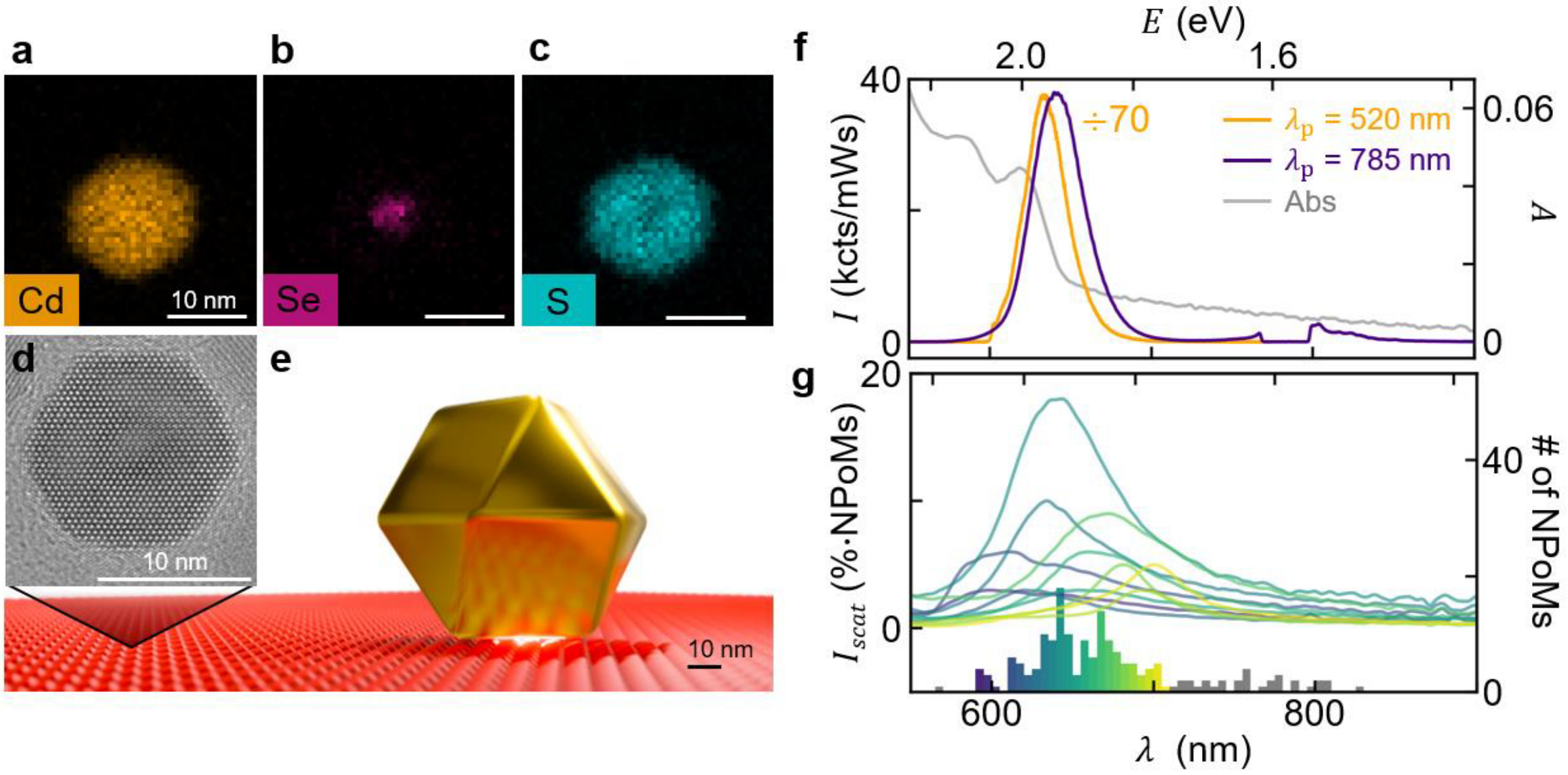

**Figure 1 | Anti-Stokes photoluminescence from monolayer QD NPoMs.** **a**, Elemental maps of a single QD showing Cd (yellow) **b**, Se (pink) and **c**, S (cyan) in a core/shell structure. **d**, High resolution atomically resolved TEM image of QDs. **e**, Schematic of QDs within an NPoM nanocavity. **f**, Power-normalised emission from a single QD NPoM under $\lambda_p$= 520 nm, $P_p$= 150 $\mu W/\mu m^2$ (yellow, ÷70) and $\lambda_p$= 785 nm, $P_p$= 200 $\mu W/\mu m^2$ (purple), with absorption spectrum of QDs dispersed in hexane (grey). Spectral notches remove the pump. **g**, Histogram of DF scattering spectra of 176 QD-filled NPoMs; left

axis is scattering intensity scaled by the number of NPoMs in that bin and right axis is number of NPoMs in histogram bins. The highest intensity spectrum of every $2^{nd}$ bin is shown; grey bins are omitted.

Under CW excitation at pump wavelength $\lambda_{\mathrm{p}}$ = 785 nm, the NPoMs exhibit strong asPL centred at 639 ± 5 nm (**SI Figure 1b-e**) corresponding to a large anti-Stokes shift of $\Delta E$ = 360 ± 15 meV or 2906 ± 121 $cm^{-1}$ (**Figure 1f**). This greatly exceeds the 20–220 meV shifts reported in previous upconversion studies.[28–30,35,44–47] Emission extends to shifts above 800 meV in the high-energy tail, and an absorption-normalised ensemble comparison gives a relative asPL/sPL signal ratio of approximately 9.5% (**SI Section S5**).

Under our measurement conditions, asPL is only detected from the NPoMs but not the bare QD monolayer on Au (**SI Figure S1a**). Together with previous observations of weak colloidal-QD asPL[28,29,44], this establishes the strong enhancement provided by the nanocavity. The asPL overlaps the Stokes-emission band obtained under above-gap excitation at $\lambda_{\mathrm{p}}$ = 520 nm (**Figure 1f**, detailed statistics in **SI Figure S1b**), with a redshift relative to sPL. Some NPoMs also show ultraweak near-infrared trap emission (**SI Section S6**) and weaker Au hot-carrier emission around the 785 nm pump (**SI Figure S5c–d**)[48].

## A resonant sub-gap excitation pathway

The asPL intensity scales approximately linearly with excitation power, $\propto P^{0.96}$, under weak 785 nm CW illumination (**Figure 2a**). This is inconsistent with unsaturated simultaneous two-photon absorption. Photoluminescence excitation spectroscopy (PLE) reveals an exponential increase towards the band edge and a distinct resonance at $\lambda_d$ = 783 ± 1 nm, approximately 360 meV below the QD exciton with a linewidth of 14 ± 4 meV (**Figure 2b,c**, $R^2$ = 0.97). The exponential background can be attributed to the Urbach absorption tail of disordered semiconductors[49,50], with an apparent Urbach energy of 16.9 ± 1.1 meV from the slope. Independently, photothermal-deflection spectroscopy gives an Urbach energy of 20.8 $\pm$ 1.8 meV for these QD films (**SI Figure S6**), indicating a relatively sharp absorption edge[49,51]. The additional narrow resonance identifies a separate sub-gap excitation pathway.

Stoichiometric disorder, strain and local electric fields can produce localised excitations and broaden absorption.[52–54] The NPoM makes weak excitation features accessible through enhanced optical coupling (estimated Purcell factor $\approx 10^4$, **SI Section S8**). The PLE resonance detuning of $\Delta E \sim$ 350 meV greatly exceeds the 2–20 meV separation between the dark J = 2 and bright J = 1 excitons[55–58], excluding ordinary band-edge fine structure as its origin and motivating a surface-state assignment.

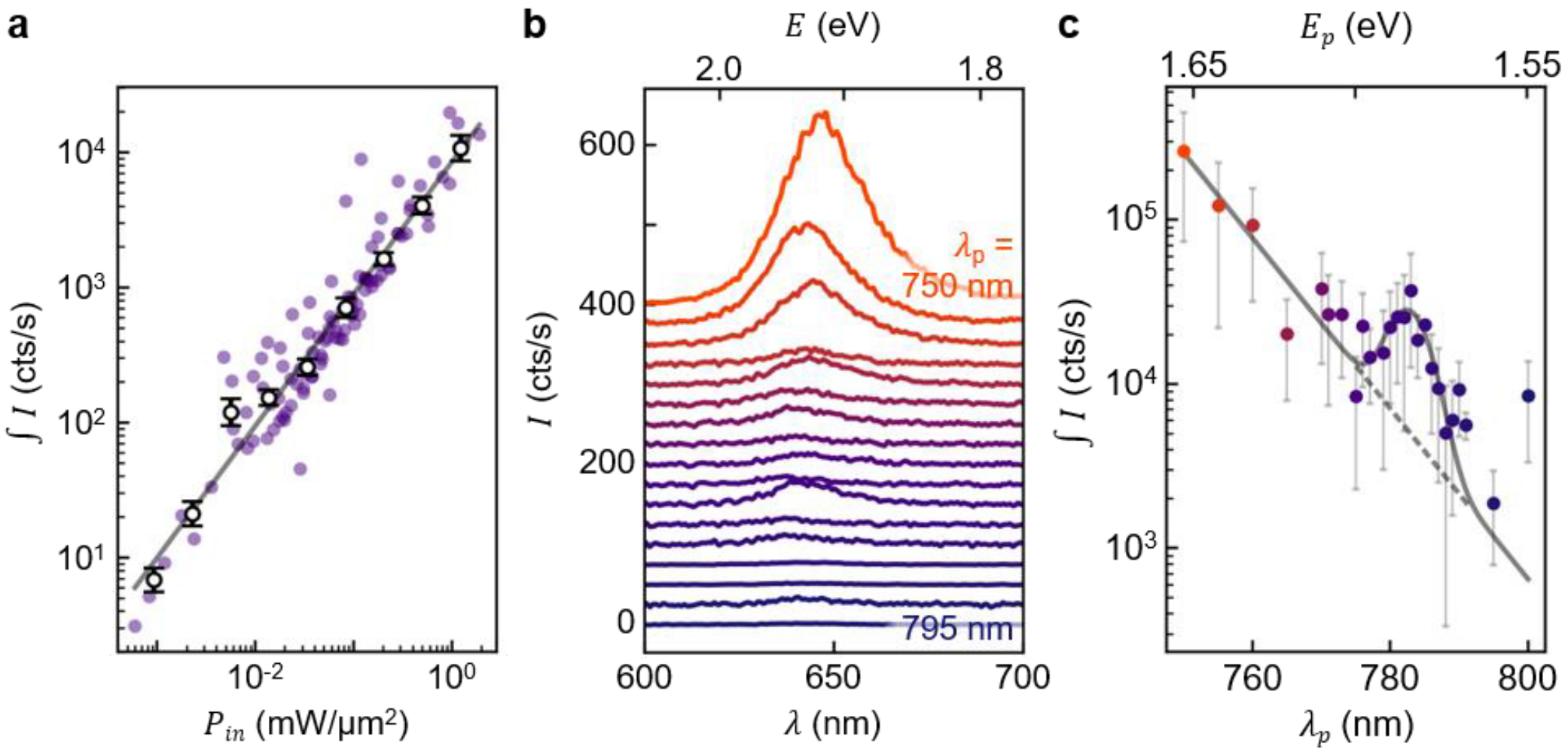

**Figure 2 | Power and excitation wavelength dependence.** **a**, asPL intensity from 10 NPoMs versus in-coupled power (**SI Section S9**) at $\lambda_{\mathrm{p}}$ = 785 nm, with geometric averages (open circles) and a linear fit. **b**, asPL spectra from a single NPoM as $\lambda_{\mathrm{p}}$ tunes from 750 nm (orange) to 795 nm (blue) at constant pump intensity 30 μW/μm$^2$. **c**, Average integrated asPL from

6 NPoMs vs. $\lambda_p$, scaled for in-coupling efficiency and normalised to the brightest NPoM’s 785 nm signal. The fit combines an exponential Urbach background with a Gaussian resonance.

## Excitation-dependent decay and fluctuating pathway modulation

We combine spectral fluctuation measurements (**Figure 3**) with time-resolved photon counting (**Figure 4**) to distinguish changes in population excitation from changes in recombination.

Continuous spectra show pronounced asPL fluctuations at $\lambda_p = 785$ nm (**Figure 3a**), contrasting with stable sPL under $\lambda_p = 633$ nm excitation of the same NPoM (**Figure 3b**). Baseline analysis (**Figure 3c, SI Figure S10**) gives a fluctuation standard deviation nearly ten times larger for asPL (**Figure 3d**). Its reproducibility across NPoMs supports an intrinsic origin. The fluctuation amplitude increases with laser power but is temperature-independent (**Figure 3e, SI Section S10**). Characteristic fluctuation frequencies remain approximately 0.2 Hz across NPoMs and the measured temperatures, powers and excitation wavelengths. Together with the confined hotspot containing at most 3 QDs, these fluctuations suggest emission dominated by a single QD near the gap centre[24,59,60], although measurements do not establish the number of contributing emitters.

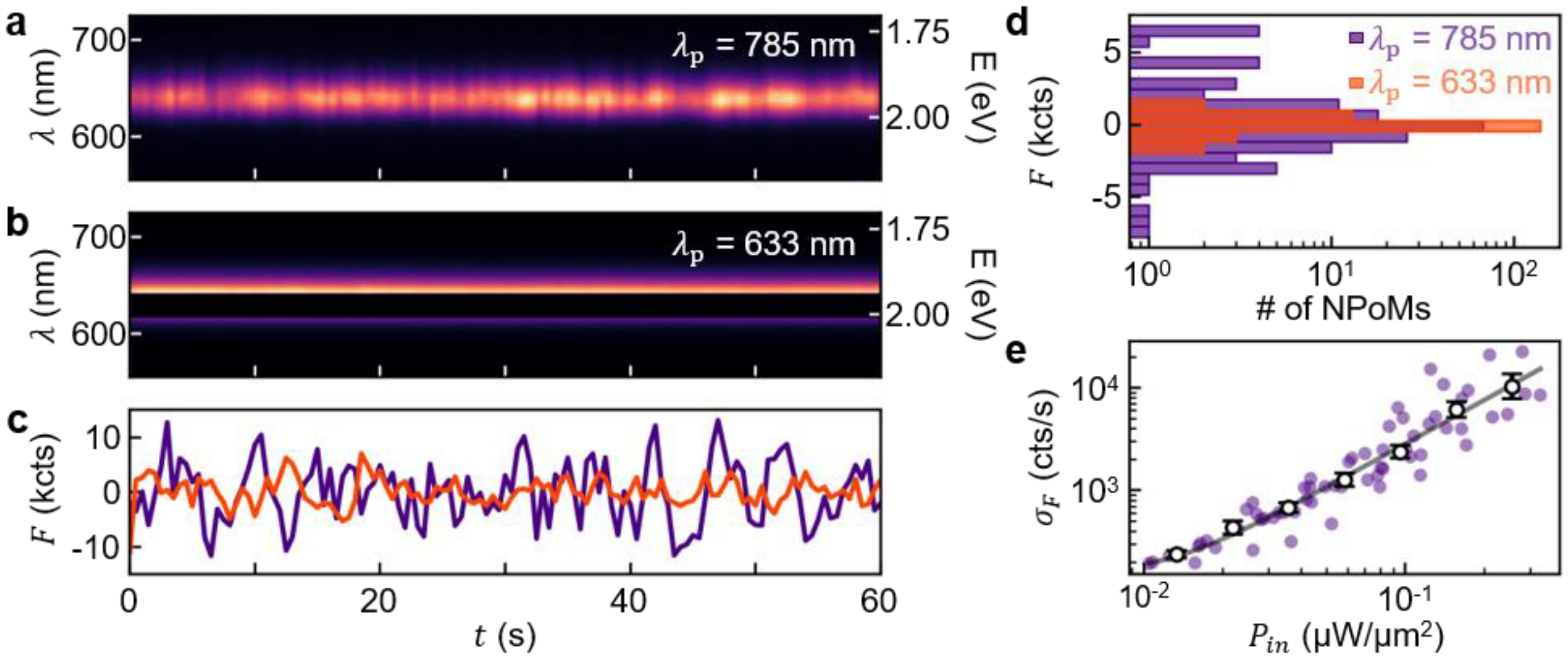

**Figure 3 | Temporal dynamics of asPL. a**,**b**, Continuous emission measurements under (a) $\lambda_p = 785$ nm, $P_p = 100$ μW, $PL_{\max} = 3.7x10^4$ cts/mW·s, $t_{int}$ = 0.5s and (b) $\lambda_p = 633$ nm, $P_p = 1$ μW/μm$^2$, $PL_{\max} = 2.8x10^6$ cts/mW·s, $t_{int}$ = 0.5s. **c,** Intensity fluctuations ($F$) extracted from a (purple) and b (orange). **d,** Fluctuation-intensity distributions for seven NPoMs under $\lambda_p = 785$ nm and $\lambda_p = 633$ nm, with $P_p = 130$ μW/μm$^2$ and $t_{int}$ = 0.5s. **e,** Fluctuation standard deviation vs. in-coupled power for 9 NPoMs with geometric averages (open circles) and quadratic fit (**SI Section S9**).

Time-resolved PL reveals biexponential decays (**Figure 4a**). The sPL components shorten from 22.9 ± 0.2 ns and 64.5 ± 0.3 ns on glass to 2.1 ± 0.2 ns and 6.9 ± 0.3 ns in the NPoM, consistent with enhanced radiative and/or non-radiative decay. For asPL in the NPoM, the components are 0.9 ± 0.2 ns and 8.8 ± 0.3 ns: the prompt component shortens, while the slow component lengthens relative to sPL. These excitation-dependent decays indicate different emitting populations or relaxation pathways.

The shorter prompt component is consistent with charged-exciton emission. Conventional band-edge negative trions can have approximately twice the neutral-exciton radiative rate, and hence half its radiative lifetime.[61] The fluorescence-lifetime intensity distribution (FLID) map (**Figure 4b**) resolves bright and dim populations with comparable mean photon delays of ~2 ns. This resembles the B-type blinking reported by Galland et al.[10], here under sub-gap excitation. The absence of a substantial photon delay change suggests that intensity fluctuations primarily alter access to the emitting state, rather than its subsequent decay.

The photon-count trace (**Figure 4c**) resolves bright and dim emission levels. Classifying 10 ms bins by intensity gives dwell-time distributions fitted by an exponentially truncated power law: $p(t) \propto t^{-\alpha} \exp(-t/t_c)$. The bright state has $\alpha$ = 1.2 ± 0.2 and $t_c$ = 1.2 s; the dim state has $\alpha$ = 1.3 ± 0.3 and $t_c$ = 0.44 s (**Figure 4d**). Together with the FLID map, these statistics favour fluctuations in the *excitation pathway* over switching dominated by Auger quenching of the emitting state.

Broad dwell-time distributions are common in QD blinking .[10,62] One-dimensional diffusive first-passage models can yield $\alpha$ = 3/2. An ideal untruncated distribution with $1 < \alpha < 2$ has a divergent mean waiting time and can produce weak ergodicity breaking. Our observed $\alpha$ are close to $\alpha$ = 3/2, and may be understood in terms of a 1D diffusive first-passage or anomalous diffusion universality class. The diffusing element might be a fluctuating coordinate such as the surface state electronic configuration.

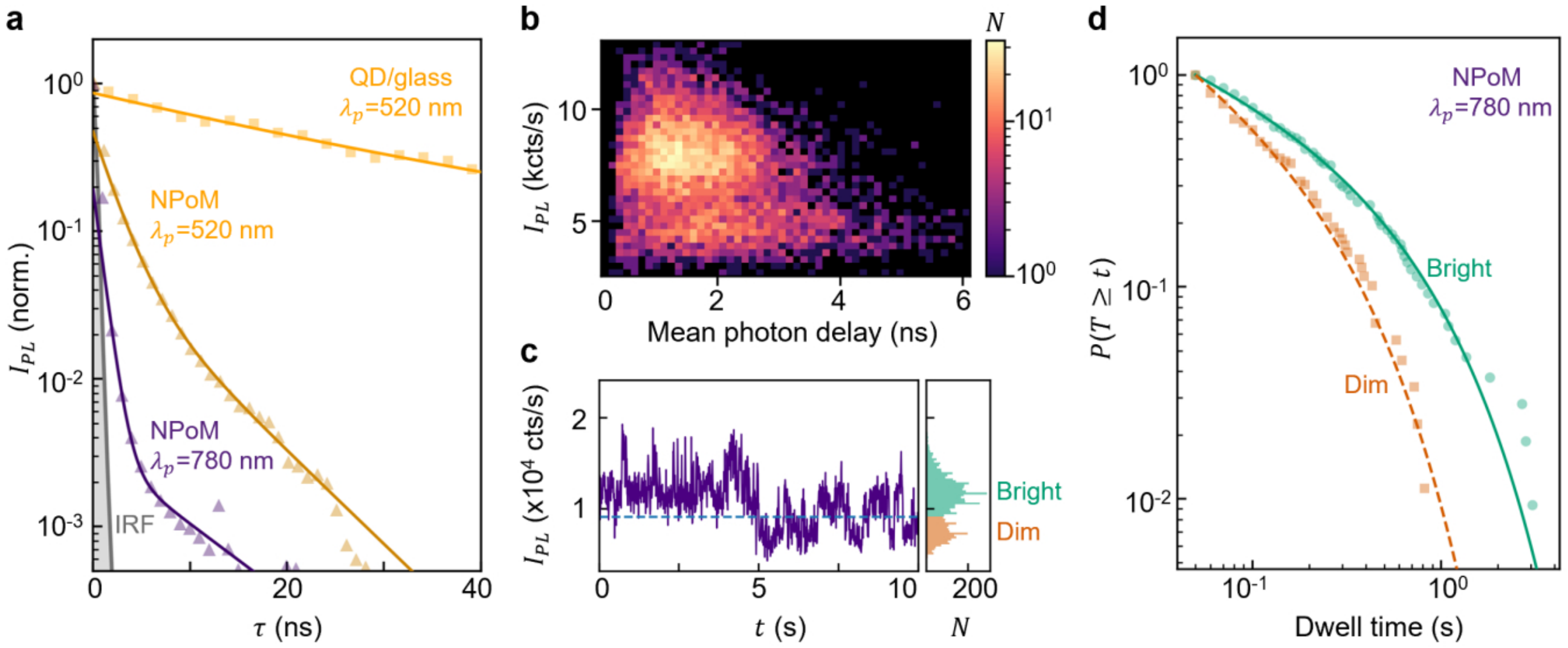

**Figure 4 | Excited-state dynamics and intensity fluctuations of QDs in a plasmonic nanocavity. a,** Normalised time-correlated single photon counting (TCSPC) decays for a QD monolayer on glass (squares, $\lambda_p$ = 520 nm) and a single QD NPoM under $\lambda_p$ = 520 nm (orange triangles) and $\lambda_p$ = 780 nm (purple triangles) excitation. Solid lines are bi-exponential tail fits (solid lines); grey shading shows the measured instrument response function (IRF, full width at half maximum 0.67 ns). Fast/slow lifetimes are 22.9/64.5 ns (QD/glass), 2.1/6.9 ns (NPoM, 520 nm) and 0.9/8.8 ns (NPoM, 780 nm). **b,** FLID map for the same NPoM at $\lambda_p$ = 780 nm. Each cell counts 10 ms bins of the photon record (5999 bins in total), classified by emission rate $I_{PL}$ and by mean photon delay after the excitation pulse. The colour scale $N$ is logarithmic and unpopulated cells are black. **c,** Photon count rate over the first 10 s of the 60 s recording (left) and the full-record histogram (right). A Gaussian-mixture threshold of 9.1 kcts $s^{-1}$ (dashed line) separates bright (teal) and dim (orange) states, occupying 69 % and 31 % of the recording. **d,** Survival functions $P(T \geq t)$ of the bright (circles) and dim (squares), with truncated power-law models obtained by maximum likelihood from the unbinned dwell times: $\alpha$ = 1.2, $t_c$ = 1.2 s over $N$ = 107 bright dwells, and $\alpha$ = 1.3, $t_c$ = 0.44 s over $N$ = 89 dim dwells. Details of fit in **SI Sections S11 and S12.**

## A surface-state-assisted charge cycle

There are several unprecedented features of the QD asPL observed within the NPoM: (1) upconversion shifts $\Delta E$ > 350 meV, reaching > 800 meV into the high energy tail; (2) relative upconversion efficiencies > 9.5 % compared to direct excitation (**SI Section S5**); (3) a narrow 14 meV PLE peak at 1.58 eV; (4) a linear power dependence; (5) increasing temporal fluctuation with pump power in asPL but not sPL (**Figure 3e**); (6) a shorter prompt asPL decay component; (7) a redshift of asPL relative to sPL; and (8) asPL across different shells (CdS, ZnS) and capping ligands (TOPO, MPA, oleate). Any proposed mechanism must account for these observations.

The excitation resonance, distinct prompt decay and bright/dim populations with similar photon delays motivate a charge-primed, surface-state-assisted pathway. **Figure 5a** sketches a possible band alignment, with the Au Fermi level within the QD gap and an electron-accepting state at the CdS-ligand-Au interface. The electron wavefunction extends into the shell, while the hole remains predominantly in the core.

In the proposed cycle (**Figure 5b**), charge priming places an electron in the conduction-band $1S_e$ state. A 785 nm photon promotes a valence-band electron into an initially empty surface state ~360 meV below the conduction edge. The resulting defect-assisted trion-like configuration, $X_d^-$, contains one conduction electron, one trapped electron and one valence-band hole. Recombination of the conduction electron with the hole produces near-band-edge emission and leaves the trapped electron behind. Repeated emission requires this electron to return to the conduction band, or equivalent charge exchange with Au. Sustained resetting must therefore supply the upconversion energy deficit. This configuration differs from a conventional band-edge trion with both electrons in conduction-band states. The available spectra and lifetimes do not uniquely distinguish these configurations or determine the charge sign. However, the redshifted asPL spectrum, fluctuation, increase in asPL upon cooling to 195K (**SI Section S13**), and reduced luminescence lifetime are all consistent with a charged trion emission.

Absorption through the Urbach tail followed by thermal promotion offers an alternative route[49], but the Boltzmann factor for bridging the observed deficit is $\exp(-\Delta E/k_B T) < 10^{-6}$. Instead asPL increases upon cooling from 298 to 194 K (**SI Section S13**), arguing against a simple thermally activated pathway with temperature-independent absorption and emission yield. Defect-related sub-gap states provide alternative intermediate configurations[63]. The linear power dependence disfavours unsaturated two-photon absorption and simple two-excitation Auger upconversion, while remaining compatible with a sequential cycle if the primed-state population is approximately constant and one optical step limits the rate.

The microscopic identity and alignment of the surface state relative to the Au Fermi level remain uncertain. In CdSe, unpassivated Cd and Se sites can form electron and hole traps, respectively[64]. CdS shells isolate the core from its surroundings[65] and confine the hole predominantly to the core[66]. Shallow electron traps associated with excess or unpassivated Cd sites can be isolated from the exciton by CdS shells of ≥2 monolayers[67–69], while deeper hole traps respond to surface treatment[70]. Surface localisation can also reduce optical coupling and radiative yield.[69]

Photoinduced hot carriers in Au could sustain charge priming and resetting through interfacial tunnelling[71] (**Figure 5c**). Changes in surface-state occupancy would then modulate absorption or resetting, producing bright and dim emission with similar decay dynamics. Atomic Au rearrangements could also alter tunnelling rates, with similar power-law atomic dynamics reported.[72]

The shell and ligand dependence tentatively favours an electron-mediated interfacial pathway. CdSe/ZnS QDs exhibit weaker asPL (**SI Figure S15**), consistent with reduced electronic coupling across the shell. Hole-passivating oleate and mercaptopropionic acid-capped CdSe/CdS QDs retain strong asPL, whereas surface trap passivating trioctylphosphine oxide-capped and ZnS-shelled QDs emit more weakly (**SI Section S14**). asPL nevertheless occurs across both shell materials and different capping ligands.

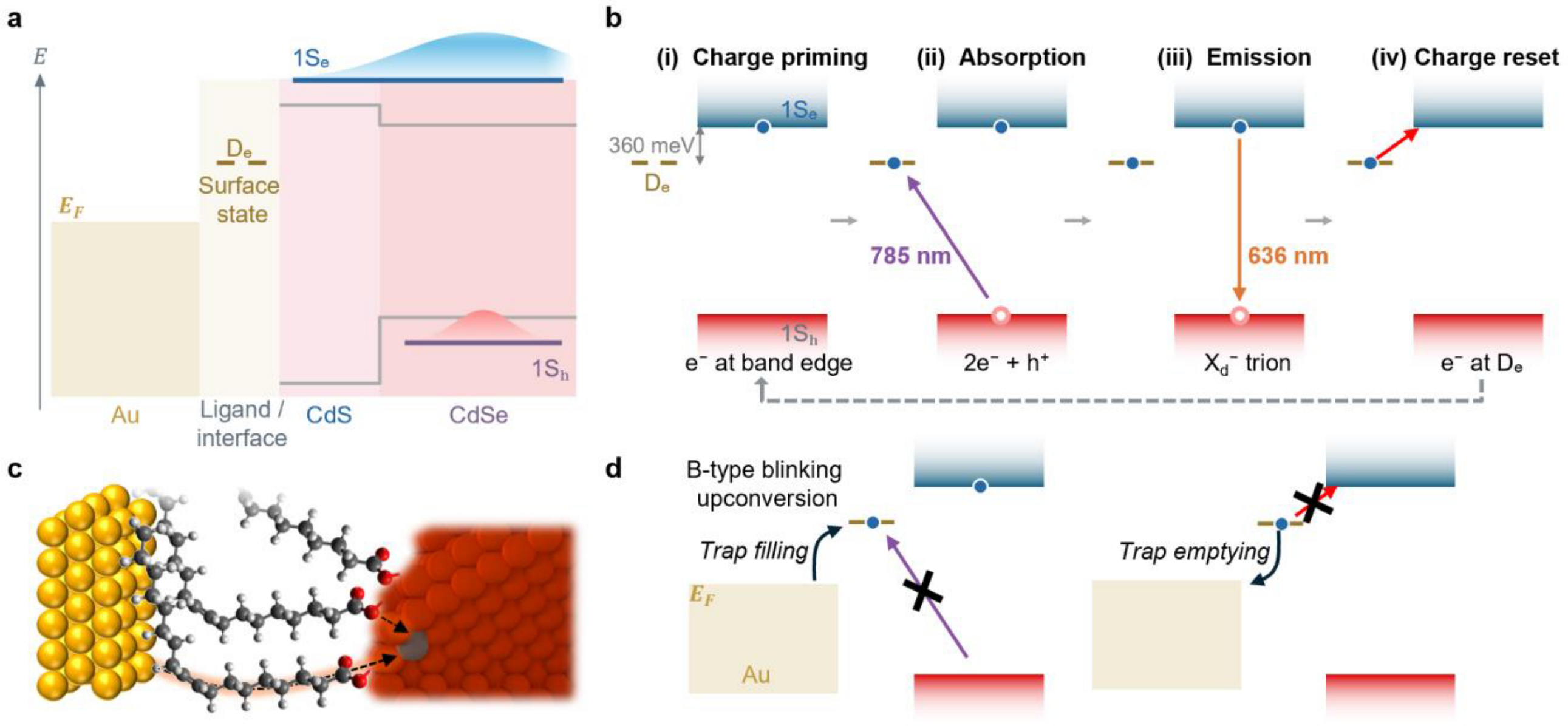

**Figure 5 | Proposed mechanism of defect-assisted trion asPL. a,** Energy levels and possible band alignment for a CdSe/CdS QD within an NPoM. **b,** Proposed charge and photoemission cycle involving the surface-state-assisted trion-like configuration $X_d^-$. **c,** Schematic of the interfacial contact and a surface state formed by an atomic vacancy at the CdS shell surface. **d,** Proposed modulation/blinking of sub-gap excitation and charge resetting by surface-state charge transfer with Au, driven by photoinduced hot carriers.

Non-equilibrium ligand vibrations offer another possible source of reset energy. Oleic acid C–H modes near 3000 $cm^{-1}$ have energies comparable to the deficit. Ligand-assisted intraband relaxation has been reported in CdSe QDs[73], and enhanced Stokes Raman scattering could pump these vibrations within the nanocavity[74,75]. Reverse energy transfer remains unproven, but either carrier-assisted or vibrational resetting could sustain non-equilibrium populations without simple Arrhenius activation.

## Strong coupling and picocavity modulation

The nanocavity also supports exciton–polariton formation (**Figure 6a**), evident in the anti-crossing and splitting of the DF scattering spectra (**Figure 6b**), consistent with previous reports[24,76]. The extracted Rabi splitting is $\Omega = 139 \pm 4$ meV (**Figure 6a, SI Section S3**). The asPL remains a single emission peak (**Figure 6b**), so these scattering features do not by themselves identify polaritons as the upconversion intermediate.

Transient enhancement of ligand Raman scattering (**SI Section S15**) reveals picocavities with optical mode volumes of approximately 1 $nm^3$ (**Figure 6c**)[77–80]. Their formation in these larger gaps is unexpected compared with earlier systems which demanded gaps below 2 nm. We tentatively attribute this to field confinement above and below each QD[24], enhanced by the QD transition dipole (**Figure 6d**). After picocavity formation, asPL and ligand Raman intensities fluctuate together (**Figure 6e**). This observed correlation shows that both signals respond to the local junction environment, supporting a role for hot carrier tunnelling in the asPL mechanism, and a common enhancement of asPL and ligand picocavity Raman emission.

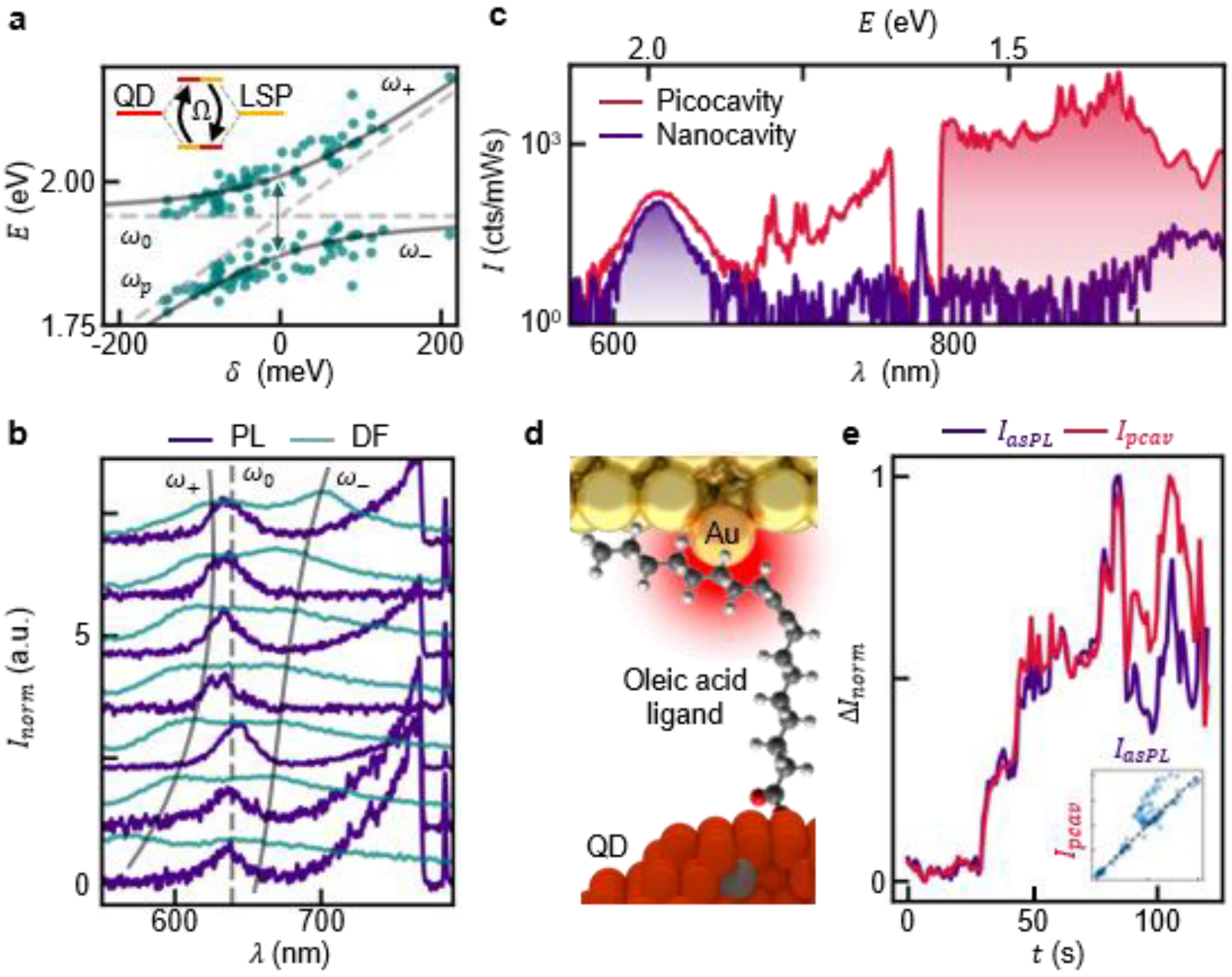

**Figure 6 | Light-matter coupling and picocavities in QD NPoM.** **a,** Extracted anti-crossing and model-derived dispersion between the QD exciton ($\omega_0$) and the plasmonic mode, yielding exciton-polariton modes $\omega_\pm$ with Rabi splitting $\Omega$ (inset). **b,** Normalised DF spectra showing splitting and anti-crossing, while asPL remains a single peak. Grey lines indicate the polariton modes. **c,** Spectra showing transient picocavity formation, with simultaneous enhancement of asPL and ligand Raman peaks. **d,** Schematic of picocavity formation from Au adatoms plucked out by laser irradiation, enhancing Raman spectra in the vicinity of the adatom (red shaded). **e,** Normalised changes in integrated asPL intensity (purple region in c) and picocavity Raman intensity (red region in c). Their correlation (inset) is consistent with a common response to local enhancement.

## Conclusions

Plasmonic nanocavities reveal near-infrared-excited QD asPL with a large energy shift of $\Delta E$ = 360 meV, providing access to otherwise weak sub-gap photophysics[26,81–88]. A narrow excitation resonance, linear power dependence and excitation-dependent decay support a surface-state-assisted pathway to emissive trion-like configurations. Bright and dim populations with similar mean photon delays suggest that fluctuations primarily modulate access to the emitting state. We propose a charge-primed cycle in which sub-gap absorption precedes near-band-edge recombination, with non-equilibrium interfacial processes supplying the energy required for repeated emission.

Exciton-polariton signatures and correlated picocavity-enhanced ligand Raman scattering show how the junction environment modifies coupled electronic, vibrational and plasmonic responses. This platform connects ligand chemistry and interfacial charge dynamics to QD emission. Controlling the proposed charged-state pathway could help manage carrier injection and sub-bandgap turn-on in low-voltage light-emitting diodes[89–91]. Selective optical access to emissive charged configurations, with spectral separation of pump and emission, also offers opportunities for quantum light sources and spin-photon interfaces, motivating direct tests of charge-state selectivity and spin preservation.

## Methods

### Assembly of monolayer quantum dot nanoparticle-on-mirror

CdSe/CdS core/shell QDs with a diameter of 12 nm (quoted 8 nm CdSe core and 2 nm CdS shell) and oleic acid ligand coating of 2 nm (Fraunhofer Ltd) were assembled into MLs using a liquid-air assembly technique[41]. For this, 2.5 mL diethylene glycol is added to a glass petri dish with 500 μL of 1 mg/ml QDs in a hexane solution, deposited on top. The container is initially covered with a glass lid, and the hexane slowly evaporates over 10 minutes, with a subsequent 10 minutes of evaporation in open air. The ML QD film forms at the interface and is transferred by gently touching the film to an Au-coated substrate which is mechanically lowered into contact. QD films can be transferred on scales of centimetres[24], are continuous and highly uniform, and can be tuned from ML to multi-layer by increasing the volume of QD solution deposited on the DEG surface. To prepare the final NPoM geometry, 80 nm diameter AuNPs are used (purchased from BBI Solutions). The AuNPs are centrifuged twice (3.0 rcf for 5 minutes) and cleaned with distilled water to remove additional citrate surfactant. 30 µL of clean AuNP solution is deposited onto the ML QD substrate for 30 s, then rinsed with deionised water to form NPoM constructs.

### TEM and EDX characterisation

Samples were drop-cast from solution onto holey-C coated Cu TEM grids. Measurements were performed on an FEI Tecnai Osiris electron microscope. The accelerating voltage was 200 kV, camera length 160 mm, probe current 0.5 nA, probe diameter 0.45 nm. TEM micrographs were acquired with a Gatan UltraScan100XP (2048 x 2048) camera with high-speed upgrade. STEM was performed using FEIs Tecnai Imaging and Analysis (TIA). The EDX detectors were FEIs Super-Z system with four Bruker silicon drift detectors.

### DF and PL characterisation

The PL and scattering measurements on single NPoMs are obtained in a home-built automatic particle tracking set-up. For scattering measurements, a white light (halogen lamp) illuminates at high angle through the outer ring of the dark field (DF) objective lens (Olympus x100 NA0.9) while the scattered light is collected at lower angles through the main, inner path. Focal spot diameter for visible light on the sample is estimated to be 1 $µm^2$. The collected scattered light then passes through a multi-mode fibre to reduce the collection area to a confocal spot and is recorded on a spectrometer (Ocean Optics QE Pro). For PL measurements, the sample is pumped through the same lens, and the signal is collected over the same collection angles. PL measurements (reference spectra, power dependence, temporal measurements) are performed with continuous-wave (CW) single-frequency diode lasers with $\lambda_p = 633$ nm (Integrated Optics, MatchBox) and $\lambda_p = 785$ nm (Integrated Optics, MatchBox) with 25 nm FWHM notch filters (Thorlabs) to remove the relevant part of the spectrum before the spectrometer. For tuned excitation measurements a CW Ti:Sapphire Laser (SolsTiS, M Squared Lasers) is used with angle-tuneable laser clean-up filters and notch filters (Thorlabs) as appropriate. The lasers were focussed to a diffraction-limited laser spot through the x100 DF objective and the laser power on the sample was kept at or below 300 µW to limit sample damage. The emitted PL was collected with the same objective and guided to a grating spectrometer (Andor Shamrock, 150 l/mm grating) with a CCD camera (Andor Newton EMCCD). The spectrometer slit width and readout lines on the CCD were limited to detect PL from a single nanoparticle. For faster integration time measurements, the integration time was kept at or above 0.5 ms to remain within the working range of the CCD. All spectra were dark count subtracted with spectra recorded on the bare Au substrate and all measurements were conducted at room temperature.

### Single-particle time-resolved single-photon counting microscopy.

Time-resolved photoluminescence was recorded on the home-built microscope with a 520 nm pulsed excitation source (PicoQuant LDH-P-C-400B, driven at 2, 5 and 10 MHz, filtered by an angle-tuned 532 nm bandpass to reduce the laser spectral side-wings). The luminescence was collected with a darkfield objective lens (Olympus, 100X, 0.9 NA) in reflection and filtered with a 550 nm long-pass before routing to a single-photon avalanche photodiode (Micro Photon Devices PDM PD-100-CTD). The arrival times of all photons were continuously recorded with a time-tagged system on a field-programmable gate array board (details in [92]). The decay trace is fitted with a bi-exponential decay. The continuous time-trace was then binned with 10 ms resolution to obtain the intensity trace for the fluctuation histograms.

### UV-vis characterisation

UV-vis absorption measurements were performed on a solution of QDs dispersed in hexane. Illumination was provided by a fibre-coupled light source (Thorlabs SLS201L) and transmitted light was coupled into a fibre and recorded on a spectrometer (Ocean Optics QE Pro). Each absorption spectrum was acquired for 5s.

### Acknowledgements

The authors thank Konstantina Armadorou for assistance with PDS measurements, and Diksha Mittal for assistance with quantum dot ligands. The authors also thank Yunzhou Deng, Shu Hu, Bart de Nijs, and Neil Greenham for valuable discussions. The authors acknowledge funding from the European Research Council (ERC) under Horizon 2020 research and innovation programme PICOFORCE (Grant Agreement No. 883703) and UKRI EP/Y008162/1, UKRI1255, UKRI3173, and UKRI2298. R.D. and C.D. acknowledge funding from the Engineering and Physical Sciences Research Council (EPSRC) Nano Doctoral Training Centre (EP/S022953/1). R.A. acknowledges support from St. John’s College Cambridge.

## Author information

**Corresponding authors**
* Rakesh Arul, ra554@cam.ac.uk
* Prof Jeremy J Baumberg, jjb12@cam.ac.uk

## Author contributions

L.B., Z.J., J.J.B. and R.A. contributed to project conception and experimental design. Z.J. contributed to early-stage observations and discussions that informed the direction of the study. L.B. and Z.J. prepared samples, performed experiments and analysed the data. R.D. performed TEM and EDX characterisation, under the supervision of C.D.. The results were discussed with all authors. The manuscript was written with contributions from all authors.

## Data availability

All the data in the current study are available from Cambridge Apollo repository, DOI assigned upon publication.

## Competing interests

The authors declare no competing interests.

## Additional information

**Supplementary information**. The Supporting Information is available free of charge on the ACS Publications website.

Characteristic quantum dot emission and variation between nanoparticle-on-mirror cavities; dark-field scattering simulations; light–matter strong coupling; long-term storage stability; relative anti-Stokes photoluminescence (asPL) efficiency and additional emission features; Urbach energy from photothermal deflection spectroscopy; Purcell factors; coupled excitation power scaling; time-resolved emission, temporal fluctuations and dwell-time statistics; temperature dependence of asPL; effects of shell material and ligands on asPL; and picocavity surface-enhanced Raman scattering and asPL analysis (PDF)